\documentclass[11pt,a4paper]{article}

\usepackage[T1]{fontenc}
\usepackage[margin=19mm]{geometry}
\usepackage{amsmath,amssymb,amsthm}
\usepackage[title]{appendix}
\usepackage[hidelinks]{hyperref}

\newcommand{\HA}{\mathop{\mathcal{H}}\nolimits}
\newcommand{\I}{\mathop{\mathbb{I}}\nolimits}
\newcommand{\tr}{\mathop{\mathrm{Tr}}\nolimits}

\theoremstyle{plain}
\newtheorem{corollary}{Corollary}
\newtheorem{theorem}{Theorem}
\newtheorem{proposition}[theorem]{Proposition}

\theoremstyle{definition}

\newtheorem{definition}{Definition}

\theoremstyle{remark}

\title{Structural relations between general symmetric informationally complete positive operator-valued measures and mutually unbiased measurements}
\author{Masakazu Yoshida\thanks{Corresponding author. Email: \href{mailto:yoshida@ise.osaka-sandai.ac.jp}{yoshida@ise.osaka-sandai.ac.jp}.}
  \and Tsubasa Saishita\thanks{Tsubasa Saishita and Yuri Serikawa contributed equally to this work.}
  \and Yuri Serikawa\footnotemark[2]}
\date{\normalsize Faculty of Design Technology, Osaka Sangyo University\\
  3-1-1 Nakagaito, Daito-shi, 574-8530, Osaka, Japan}

\begin{document}
\maketitle

\begin{abstract}
GSIC POVMs and MUMs serve as generalizations of symmetric informationally complete (SIC) POVMs and mutually unbiased bases (MUBs), respectively. 
Both GSIC POVMs and MUMs are suitable for linear quantum state tomography. 
In this work, we investigate the relationship between GSIC POVMs and MUMs by employing mutually unbiased striations (MUSs), 
and we present simple and conceptually transparent constructions of MUMs from GSIC POVMs, and vice versa. 
In these constructions, the efficiency parameter of MUMs is shown to be a monotonically increasing function of that of GSIC POVMs, and vice versa. 
Interestingly, SIC POVMs and MUBs are not only unnecessary but also excluded in certain constructions, underscoring the distinctive relationship between GSIC POVMs and MUMs revealed in this study. 
\end{abstract}

\begin{center}
\end{center}

\begin{quote}
\small
This preprint has not undergone peer review (when applicable) or any post-submission improvements or corrections.
The Version of Record of this article is published in \emph{International Journal of Theoretical Physics}, and is available online at \url{https://doi.org/10.1007/s10773-025-06191-3}.
\end{quote}

\section{Introduction}\label{intro}
Quantum state tomography is a technique for fully characterizing quantum states and plays an essential role in advancing quantum technologies, 
including quantum computing, quantum cryptography, and quantum sensing. 
Among various approaches to quantum state tomography, linear quantum state tomography is particularly significant, 
where the density matrix representing a quantum state is reconstructed directly from statistical data obtained through quantum measurements. 
Examples of linear tomography methods include those using expectation values \cite{Kimura2005} or measurement outcome probabilities \cite{Renes2004}. 
Among these measurement-based methods, informationally complete (IC) positive operator-valued measures (POVMs) \cite{Prugoveki1977,Busch1989,Busch1991,DAriano2004} stand out as representative approaches 
because they allow for the unique and efficient determination of quantum states from a minimal set of measurement statistics.
Prominent examples of IC POVMs are general symmetric informationally complete (GSIC) POVMs \cite{Appleby2007,Gour2014,Yoshida2022} and mutually unbiased measurements (MUMs) \cite{Kalev2014}, 
which present intriguing possibilities from both theoretical and practical perspectives. 

A GSIC POVM is an optimal measurement for linear quantum state tomography among minimal IC POVMs with a given average purity of a POVM \cite{Zhu2014}. 
GSIC POVMs are characterized by the strong symmetric trace conditions described below. 
The construction of GSIC POVMs has been demonstrated in all dimensions \cite{Appleby2007,Gour2014,Yoshida2022}. 
A GSIC POVM reduces to a symmetric informationally complete (SIC) POVM when each POVM element is of rank one \cite{Renes2004}. 
Although SIC POVMs have been explicitly constructed in several dimensions \cite{Scott2010,Appleby2018,Grassl2017}, 
their existence in all dimensions remains an open problem (see \cite{Fuchs2017} for a detailed overview). 
While a GSIC POVM consists of a single measurement, MUMs are composed a set of POVMs. 
MUMs are also characterized by the strong symmetric trace conditions described below. 
MUMs have also been constructed in all finite dimensions \cite{Kalev2014}. 
When each POVM element in a MUM is of rank one, the measurement reduces to a set of mutually unbiased bases (MUBs). 
MUMs are called mutually unbiased bases (MUBs) if each POVM element of the MUMs is rank $1$. 
The existence of complete sets of MUBs has been established in prime power dimensions \cite{Ivonovic1981,Wootters1989}, 
but whether such sets exist in all dimensions is still an unresolved question. 

As outlined above, GSIC POVMs and MUMs share several important structural and operational similarities, 
including the symmetric trace conditions and their applicability to linear quantum state tomography. 
Motivated by these parallels, connections between SIC POVMs and MUBs (where both exist) have been actively investigated \cite{2004quant.ph..6175G,Wootters2006}, 
particularly with regard to constructing one from the other \cite{Beneduci2013}. 
This connection between SIC POVMs and MUBs carries both practical and theoretical significance in the context of quantum measurement. 
On the practical side, a particularly important implication lies in the interpretation of a SIC POVM as a joint measurement for MUBs in the probabilistic sense. 
Specifically, probability distribution of $d^2$ outcomes of a SIC POVM uniquely determines probability distribution of $d$ outcomes of each of the $d+1$ MUBs. 
Conversely, the measurement statistics of MUBs can be combined to reconstruct the measurement statistics of a SIC POVM. 
From a theoretical perspective, this connection has the potential to provide a promising approach to the longstanding open problems concerning the general existence of SIC POVMs and MUBs. 
By reformulating these questions in terms of joint measurements for SIC POVMs and MUBs, 
one may open the possibility of approaching them through operational and constructive techniques grounded in quantum measurement theory. 
At a combinatorial level, this connection bridges the domains of finite geometry and quantum information, suggesting that combinatorial design theory may provide key tools for resolving structural questions concerning SIC POVMs and MUBs. 

The primary aim of this study is to generalize the established connection between SIC POVMs and MUBs 
by investigating the structural and operational relationships of their broader counterparts, GSIC POVMs and MUMs.
Through this analysis, we seek to deepen our understanding of the previously studied interplay between SIC POVMs and MUBs,
with particular focus on the joint measurement structures and the potential for unified frameworks that extend beyond the idealized rank $1$ setting. 

First, we establish a comprehensive connection between GSIC POVMs and MUMs based on the previously known constructions of both. 
This connection can be formulated independently of the dimension and specific parameters of GSIC POVMs and MUMs. 
However, this connection requires the construction of a traceless Hermitian orthonormal basis by means of either GSIC POVMs or MUMs,
a process that typically involves a technically intricate formulation. 
Therefore, to simplify the construction and offer a more transparent framework, 
we employ mutually unbiased striations (MUSs) \cite{Wootters2006}, which are also known as orthogonal Latin squares or Cartesian partitions satisfying the $1$-overlap property, as a central tool. 
In particular, we provide explicit constructions of MUMs from GSIC POVMs (Theorems \ref{Thm_GSIC_MUM} and \ref{Thm_GSIC_MUM_app}), 
and conversely, constructions of GSIC POVMs from MUMs (Theorems \ref{Thm_MUM_GSIC} and \ref{Thm_MUM_GSIC_app}). 
These constructions indicate that the connection between GSIC POVMs and MUMs is not unique, suggesting the possibility of exploring their relationship from multiple perspectives. 

Analogous constructions between mutually unbiased POVMs and SIC POVMs have been presented in previous work \cite{Beneduci2013}. 
In our study, by replacing mutually unbiased POVMs (or SIC POVMs, respectively) with MUMs (or GSIC POVMs, respectively), 
we obtain similar constructions for MUMs and GSIC POVMs, as demonstrated in Theorems \ref{Thm_GSIC_MUM} and \ref{Thm_MUM_GSIC_app}. 
Consequently, the structure of our constructions for MUMs and GSIC POVMs closely parallels that of mutually unbiased POVMs and SIC POVMs, respectively. 
At the same time, our analysis also highlights aspects that have not been thoroughly explored in previous studies, such as the efficiency parameters and the positivity of the POVMs. 
By contrast, Theorems \ref{Thm_GSIC_MUM_app} and \ref{Thm_MUM_GSIC} present MUMs and GSIC POVMs in original forms that differ from those previously reported in the literature. 
The corresponding efficiency parameters and positivity conditions are also explicitly verified for these constructions. 
It should be noted, however, that in general, MUBs and SIC POVMs cannot be constructed directly using the proposed methods. 
Notably, these construction methods provide meaningful insights into the structural relationship between their generalized counterparts. 
Interestingly, in the two-dimensional case, even GSIC POVMs that are not SIC POVMs can be used to construct MUBs, and likewise, 
MUMs that are not MUBs can serve as the basis for constructing SIC POVMs. 
Moreover, in certain constructions, MUMs and GSIC POVMs that are not MUBs and SIC POVMs, respectively, can be used to construct GSIC POVMs and MUMs, 
whereas the use of MUBs and SIC POVMs themselves is incompatible with these constructions. 

The remainder of this paper is organized as follows. 
In Section \ref{rev_GSIC_MUM}, we review GSIC POVMs and MUMs, focusing on their definitions, their roles in linear quantum state tomography, and existing construction methods. 
We also introduce constructions of GSIC POVMs and MUMs by using complete orthogonal basis (COB). 
In Section \ref{const_GSIC_MUM}, we clarify the connection between GSIC POVMs and MUMs, and provide explicit constructions of GSIC POVMs from MUMs, and vice versa. 
The structural correspondences among the constructions and the attainability of efficiency parameters are discussed in Section \ref{disc}. 
Finally, we summarize this paper in Section \ref{sum}. 


\section{GSIC POVM and MUM}\label{rev_GSIC_MUM}
\subsection{Basics of GSIC POVM and MUMs} 
In this section, we review the definitions and fundamental properties of general symmetric informationally complete (GSIC) POVMs and mutually unbiased measurements (MUMs), 
and introduce related concepts necessary for our results. 
Throughout this study, we denote by $\HA$ a finite-dimensional Hilbert space with dimension $d\geq 2$,  
and by $H_0$ the $d^2-1$ dimensional real linear space consisting of all traceless Hermitian operators on $\HA$ with the Hilbert-Schmidt inner product $\tr AB$ for $A,B\in H_0$. 
All POVM elements are assumed to be operators acting on $\HA$. 

We begin by recalling the definition and basic properties of GSIC POVMs, 
including the tomographic expression of quantum states based on GSIC POVMs and a representative construction method. 
These formulations and results are primarily based on reference \cite{Gour2014}. 

\begin{definition} 
A POVM $(G_k)_{k=1}^{d^2}$ is called a GSIC POVM if  
\begin{equation}
\tr G_kG_l = a\delta_{kl}+b(1-\delta_{kl}), \label{GSIC_cnd}
\end{equation}
where $a$ and $b$ are constants that depend only on the dimension $d$. 
\end{definition}

From this definition, it follows that $b=\frac{1-ad}{d(d^2-1)}$ and $\tr G_k=\frac{1}{d}$. 
The range of $a$ is given by 
\begin{equation}
\frac{1}{d^3} < a \leq \frac{1}{d^2}. 
\end{equation} 
The lower bound $a =\frac{1}{d^3}$ corresponds to $G_k=\frac{\I}{d^2}$, which is excluded as it does not allow for quantum state tomography. 
On the other hand, the equality in the upper bound holds if and only if $(G_k)_{k=1}^{d^2}$ forms a SIC POVM (i.e., each POVM element is rank $1$). 
Therefore, we call $a$ the efficiency parameter of GSIC POVMs. 
Any quantum state $\rho$ (i.e., a density operator on $\HA$ such that $\tr \rho =1$ and $\rho\geq 0$) can be expressed as 
$
\rho=\sum_{k=1}^{d^2}p_k\frac{d}{a d^3-1}\{(d^2-1)G_k-(1-ad)\I\} 
$, where $p_k=\tr G_k\rho$ is the probability of obtaining an outcome $k$ when the GSIC POVM measurement $(G_k)_{k=1}^{d^2}$ is performed in the quantum state $\rho$. 

The construction of GSIC POVMs has been previously demonstrated. 
Let $\{F_n\}_{n=1}^{d^2-1}$ be an orthonormal basis for $H_0$, 
such that $F_n^\dagger = F_n$, $\tr F_n = 0$, and $\tr(F_n F_{n'}) = \delta_{nn'}$ (specific examples include the generalized Gell-Mann matrices). 
A GSIC POVM can be constructed as follows:
\begin{eqnarray} 
G_n &=& \frac{\I}{d^2} + t \left\{ F - d(d+1) F_n \right\} \quad (n = 1, 2, \dots, d^2 - 1), \label{pre_const_GSIC1} \\
G_{d^2} &=& \frac{\I}{d^2} + t(d+1) F, \label{pre_const_GSIC2}
\end{eqnarray} 
where $F = \sum_{n=1}^{d^2-1} F_n$, 
and $t$ is an appropriate constant chosen such that $G_k \geq 0$ for all $k$. 

We now turn to MUMs, presenting their definition and fundamental properties, including their role in quantum state tomography and typical construction methods. 
These formulations and results are primarily based on reference \cite{Kalev2014}. 
\begin{definition} 
$d+1$ POVMs $(M_i^{(J)})_{i=1}^{d}$ ($J=1,2,\ldots , d+1$) are called MUMs if 
\begin{eqnarray}
\tr M_i^{(J)} &=& 1, \\
\tr M_i^{(J)}M_{i'}^{(J')} &=& \delta_{JJ'}\delta_{ii'}\kappa+\delta_{JJ'}(1-\delta_{ii'})\frac{1-\kappa}{d-1} + (1-\delta_{JJ'})\frac{1}{d},  
\end{eqnarray}
where $\kappa$ is a constant that depend only on the dimension $d$. 
\end{definition}

The range of $\kappa$ is given by 
\begin{equation}
\frac{1}{d} <  \kappa \leq 1. 
\end{equation}
The lower bound $\kappa =\frac{1}{d}$ corresponds to $M_i^{(J)}=\frac{\I}{d}$, which is excluded as it does not allow for quantum state tomography. 
On the other hand, the equality in the upper bound holds if and only if $(M_i^{(J)})_{i=1}^d$ ($J=1,2,\ldots , d+1$) forms MUBs (i.e., each POVM element is rank $1$). 
Therefore, we call $\kappa$ the efficiency parameter of MUMs. 
Any quantum state $\rho$ can be expressed as 
$\rho=\sum_{J=1}^{d+1} \sum_{i=1}^{d} p_i^{(J)}\frac{d-1}{\kappa d-1}\left(M_i^{(J)}-\frac{d-\kappa}{d^2-1}\I \right)$, 
where $p_i^{(J)}=\tr M_i^{(J)}\rho$ is the probability of obtaining an outcome $i$ when the POVM measurement $(M_i^{(J)})_{i=1}^d$ is performed in the quantum state $\rho$. 

The construction of MUMs has been previously demonstrated. 
Let $(F_n)_{n=1}^{d^2-1}$ be an orthonormal basis for $H_0$. 
$(F_n)_{n=1}^{d^2-1}$ be re-labeled as $(F_{m,J})_{m=1,J=1}^{d-1,d+1}$. 
MUMs are constructed as follows: 
\begin{eqnarray}
M_m^{(J)} &=&  \frac{\I}{d}+t'\{F^{(J)}-(d+\sqrt{d})F_{m,J}\} \quad (m=1,2,\ldots , d-1), \label{pre_const_MUM1}\\
M_d^{(J)} &=&  \frac{\I}{d}+t'(1+\sqrt{d})F^{(J)}, \label{pre_const_MUM2}
\end{eqnarray}
where $F^{(J)}=\sum_{m=1}^{d-1}F_{m,J}$ and $t'$ is an appropriate constant chosen such that $M_i^{(J)}\geq0$ for all $J$ and $i$. 

We now introduce concepts related to GSIC POVMs and MUMs that serve primarily mathematical purposes and do not require positivity. 
An operator set $(G_k)_{k=1}^{d^2}$ is called a general symmetric informationally complete system (GSIC system) 
if $\sum_{k=1}^{d^2}G_k = \I$ and $\tr G_kG_l = a'\delta_{kl}+b'(1-\delta_{kl})$, i.e., a GSIC sysmte is a GSIC POVM without positivity. 
The free parameter $a'$ must satisfies $b'=\frac{1-a'd}{d(d^2-1)}$ and $\frac{1}{d^3} < a' \leq \frac{1}{d^2}$. 
A GSIC system with the free parameter $a'=\frac{1}{d^2}$ is referred to a SIC system \cite{Beneduci2013}. 
Likewise, $d+1$ operator sets $(M_i^{(J)})_{i=1}^{d}$ ($J=1,2,\ldots , d+1$) are called a mutually unbiased system (MU system) if 
$\sum_iM_i^{(J)}=\I$, $\tr M_i^{(J)}=1$, and $\tr M_i^{(J)}M_{i'}^{(J')} = \delta_{JJ'}\delta_{ii'}\kappa'+\delta_{JJ'}(1-\delta_{ii'})\frac{1-\kappa'}{d-1}+ (1-\delta_{JJ'})\frac{1}{d}$, i.e., MU system is MUMs without the positivity. 
The free parameter $\kappa'$ satisfies $\frac{1}{d} <  \kappa' \leq 1$. 

\subsection{Constructions of GSIC POVM and MUM by using COB}
One of the authors, together with Kimura \cite{Yoshida2022}, proposed an alternative method for constructing GSIC POVMs using a complete orthogonal basis (COB), 
which replaces the asymmetrical structure of the earlier approach with a symmetric one. 

\begin{definition}
An operator basis $(A_k)_{k=1}^{d^2}$ for the $d^2$-dimensional space consisting of all Hermitian operators on $\HA$ is called a COB 
if $\tr A_kA_l=\frac{\delta_{kl}}{d}$ and $\sum_{k=1}^{d^2}A_k=\I$. 
\end{definition}

\begin{theorem}\label{Thm_YK22} (\cite{Yoshida2022}) 
Let $(A_k)_{k=1}^{d^2}$ be a COB. 
Define $\lambda^* := \frac{1}{1+d^2\tau}$, where $\tau = \max_{k=1,2,\ldots ,d^2}\{ |m_k| \mid \text{$ m_k$ the minimum eigenvalue of $G_k$}\}$. 
For any $\lambda \in (0,\lambda^* ]$, 
\begin{equation}\label{COB_GSIC}
G_k = \lambda A_k + (1-\lambda )\frac{\I}{d^2} \quad (k=1,2,\ldots , d^2), 
\end{equation}
forms a GSIC POVM. 
Conversely, for any GSIC POVM $(G_k)_{k=1}^{d^2}$ with the efficiency parameter $a$, 
$(A_k)_{k=1}^{d^2}$ given by \eqref{COB_GSIC} with $\lambda = \sqrt{\frac{ad^3-1}{d^2-1}}$ forms a COB. 
\end{theorem}

Inspired by the COB-based construction of GSIC POVMs, we present a method for constructing MUMs by using a COB. 
As a first step, we derive a traceless Hermitian orthonormal basis for $H_0$ from a COB. 

\begin{proposition}\label{COB_ONB}
Let $(A_k)_{k=1}^{d^2}$ be a COB. 
Define $(F_n)_{n=1}^{d^2-1}$ as 
\begin{equation}\label{COB_ONB_eq}
F_n := \frac{1}{\sqrt{d}(d+1)}\{ dA_{d^2}-d(d+1)A_n + \I\} \quad (n=1,2,\ldots , d^2-1) . 
\end{equation}
Then $(F_n)_{n=1}^{d^2-1}$ forms a traceless Hermitian orthonormal basis for $H_0$. 
\end{proposition}

\begin{proof}
We show that each $F_n$ satisfies the the following properties: $F_n^\dagger = F_n$, $\tr F_n = 0$, and $\tr(F_n F_{n'}) = \delta_{nn'}$. 
Since each $A_k$ in the $(A_k)_{k=1}^{d^2}$ is an Hermitian operator, we have  
$F_n^\dagger = \frac{1}{\sqrt{d}(d+1)}\{ dA_{d^2}^\dagger-d(d+1)A_n^\dagger + \I\} = F_n$. 
Next we evaluate the trace of $F_n$. 
By $\sum_{k=1}^{d^2}A_k = \I$ and $\tr A_kA_l=\frac{\delta_{kl}}{d}$, one has $\tr A_k = \tr A_k(\sum_{l=1}^{d^2}A_l) = \frac{1}{d}$. 
Hence, we observe $\tr F_n = \frac{1}{\sqrt{d}(d+1)}\{ d\tr A_{d^2}-d(d+1)\tr A_n + \tr \I\} = 0$. 
Finally, we evaluate $\tr(F_n F_{n'})$. 
By $\tr A_kA_l=\frac{\delta_{kl}}{d}$, we observe 
$\tr(F_n F_{n'}) = \frac{1}{\sqrt{d}(d+1)}\tr [\{ dA_{d^2}-d(d+1)A_n + \I\}\{ dA_{d^2}-d(d+1)A_{n'} + \I\}] = \delta_{nn'}$. 
\end{proof} 

As a corollary, we immediately obtain the following result that provides a method for constructing MUMs from a given COB. 

\begin{corollary}\label{COB_MUM} 
Let $(A_k)_{k=1}^{d^2}$ be a COB. 
Then, by defining $(F_n)_{n=1}^{d^2-1}$ according to \eqref{COB_ONB_eq} and relabeling them as $(F_{m,J})_{m=1,J=1}^{d-1,d+1}$, 
one obtains a traceless Hermitian orthonormal basis suitable for the construction of MUMs via \eqref{pre_const_MUM1} and \eqref{pre_const_MUM2}. 
\end{corollary}

Corollary 1 enables the construction of MUMs using a COB. 
However, even when \eqref{pre_const_MUM1} and \eqref{pre_const_MUM2} are rewritten with reference to \eqref{COB_ONB_eq}, 
the resulting structure unfortunately remains asymmetrical. 

In contrast, when a COB is used to derive a traceless Hermitian orthonormal basis via \eqref{COB_ONB_eq}, 
the resulting GSIC POVM constructed through \eqref{pre_const_GSIC1} and \eqref{pre_const_GSIC2} exhibits a fully symmetric structure, effectively eliminating the asymmetry present in the previous construction as follows. 
By \eqref{COB_ONB_eq}, we have 
\begin{eqnarray}
F-d(d+1)F_n &=& \frac{1}{\sqrt{d}} \{ d^2(d+1)A_n-(d+1)\I\} \quad (n= 1,2,\ldots ,d^2-1\}, \\
(d+1)F &=& \frac{1}{\sqrt{d}} \{ d^2(d+1)A_{d^2}-(d+1)\I\} 
\end{eqnarray}
for a COB $(A_k)_{k=1}^{d^2}$, where $F:=\sum_{n=1}^{d^2-1}F_{n}$. 
Therefore, we can rewrite \eqref{pre_const_GSIC1} and \eqref{pre_const_GSIC2} in the following symmetric form: 
\begin{eqnarray}
G_k &=& \frac{\I}{d^2} +t\frac{1}{\sqrt{d}} \{ d^2(d+1)A_k-(d+1)\I\} \\
&=& t\frac{d^2(d+1)}{\sqrt{d}}A_k + \left\{1 - t\frac{d^2(d+1)}{\sqrt{d}}\right\}\I 
 \quad (k=1,2,\ldots ,d^2). \label{COB_GSIC2}
\end{eqnarray}
By employing COBs, the derivation of \eqref{COB_GSIC2} provides an alternative route to Theorem \ref{Thm_YK22}, 
demonstrating that the previously construction reduces to the symmetric form given in \eqref{COB_GSIC}.


\section{Connection between GSIC POVM and MUM}\label{const_GSIC_MUM}
First, we revisit the previously established constructions of MUMs and GSIC POVMs. 
By solving \eqref{pre_const_GSIC1} and \eqref{pre_const_GSIC2} for $F_n$ in the previous construction of GSIC POVM $(G_k)_{k=1}^{d^2}$, we obtain 
\begin{equation}
F_n = \frac{1}{td(d+1)^2}\left\{\frac{\I}{d} + G_{d^2}-(d+1)G_n\right\} \quad (n=1,2,\ldots ,d^2-1), \label{OB_GSIC}
\end{equation}
where $t$ is a constant satisfying $a=\frac{1}{d^3}+t^2(d-1)(d+1)^3$ for the efficiency parameter $a$ of the GSIC. 
It follows that $(F_n)_{n=1}^{d^2-1}$ forms an orthonormal basis for $H_0$. 
Therefore, we can construct MUMs using \eqref{pre_const_MUM1}, \eqref{pre_const_MUM2}, and the orthonormal basis derived from the GSIC POVM via \eqref{OB_GSIC}. 
In a similar manner, by solving \eqref{pre_const_MUM1} and \eqref{pre_const_MUM2} for $F_{m,J}$ in the previous construction of MUMs $(M_i^{(J)})_{i=1}^{d}$ ($J=1,2,\ldots , d+1$), we obtain 
\begin{eqnarray}
F_{m,J} = \frac{1}{t'(1+\sqrt{d})(d+\sqrt{d})} \left\{ c_dM_m^{(J)} - \sum_{m'\neq m}^{d-1}M_{m'}^{(J)}-\left(c_d-\frac{d-1}{d}\right)\I\right\} \label{OB_MUM}\\
 (m=1,2,\ldots ,d-1, \ J=1,2,\ldots d+1) \nonumber, 
\end{eqnarray}
where $t'$ is a constant such that $\kappa = \frac{1}{d} + t'^2 (1+\sqrt{d})^2(d-1)$ for the efficiency parameter $\kappa$ of the MUMs, and $c_d=-\sqrt{d}-2$. 
It follows that $(F_n)_{n=1}^{d^2-1}$, obtained by relabeling $(F_{m,J})_{m=1,J=1}^{d-1,d+1}$, forms an orthonormal basis for $H_0$. 
Therefore, we can construct MUMs using \eqref{pre_const_GSIC1}, \eqref{pre_const_GSIC2}, and the orthonormal basis derived from the GSIC POVM via \eqref{OB_GSIC}. 
As shown above, the previous constructions establish a comprehensive connection between MUMs and GSIC POVMs.  However, this connection involves intricate expressions. 
To address this, we present simplified and suggestive constructions of MUMs by means of GSIC POVMs and vice versa. 
Our constructions make essential use of mutually unbiased striations (MUSs) (orthogonal Latin squares, or Cartesian partitions that share the $1$-overlap property) \cite{Wootters2006}. 

\begin{definition} 
A subset of $M(d^2)=\{ 1,2,\ldots , d^2\}$ is called a line. 
A set of $d$ lines $(L_i)_{i=1}^d$ ($L_i\subset M(d^2)$) is called striations of $M(d^2)$ if $\# (L_i\cap L_j) = d\delta_{ij}$, 
where $\# A$ denotes the number of elements of a set $A$. 
Two striations $(L_i)_{i=1}^d$ and $(L'_i)_{i=1}^d$ are called mutually unbiased if $\#(L_i\cap L'_j) = 1$ for all $i$ and $j$. 
The set of striations $(L_i^{(J)})_{i=1}^d$ ($J=1,2,\ldots ,N_{d}$) is called mutually unbiased striations (MUSs) if any pair of striations is mutually unbiased: 
\begin{equation}
\# (L_i^{(J)}\cap L_{i'}^{(J')}) = d\delta_{JJ'}\delta_{ii'} + (1-\delta_{JJ'}). 
\end{equation}
MUSs with $N_{d}=d+1$ is called complete. 
\end{definition}

See Appendix \ref{App_ex} for examples of complete sets of MUSs. 
The following results are summarized in \cite{Wootters2006}: 
(i) $N_d \leq d+1$ for any $d$, 
(ii) the upper bound can be achieved if $d$ is a prime power, 
(iii) $N_6 \leq 3$, 
(iv) if $d-1$ or $d-2$ is divisible by four, and if $d$ is not the sum of the squares of two integers, then $N_d < d+1$, 
and (v) $N_{10} < 11$. 

For the construction of GSIC POVMs by means of MUMs, we use the following decision function $s$. 
Let $(L_i^{(J)})_{i=1}^d$ ($J=1,2,\ldots ,d+1$) be a complete set of MUSs. 
Define the decision function 
\begin{equation}
s: M(d^2)\times M(d+1) \rightarrow M(d) 
\end{equation} 
by $s(k,J)=i$ such that $k\in L_i^{(J)}$. 
Notice that such a function is uniquely determined because $(L_i^{(J)})_{i=1}^d$ for each $J$ forms a partition of $M(d^2)$. 

We now present two constructions of MUMs by means of GSIC POVMs. 
See Appendix \ref{App_ex_MUM} for examples of the constructed MUMs in the following theorems. 

\begin{theorem}\label{Thm_GSIC_MUM} 
Let $(G_k)_{k=1}^{d^2}$ be a GSIC POVM with the efficiency parameter $a$, 
and let $(L_i^{(J)})_{i=1}^d$ ($J=1,2,\ldots ,d+1$) be a complete set of MUSs. 
Define 
\begin{equation}
M_i^{(J)} = \sum_{k\in L_i^{(J)}}G_k \quad (i=1,2,\dots,d,\ J=1,2,\dots,d+1). \label{GSIC_MUM}\\
\end{equation}
Then, $(M_i^{(J)})_{i=1}^d$ ($J=1,2,\ldots , d+1$) form MUMs with the efficiency parameter 
$\frac{1}{d} < \kappa =\frac{ad^2+1}{d+1} \leq \frac{2}{d+1}$. 
\end{theorem} 

\begin{proof}
To prove the theorem, we first verify that $(M_i^{(J)})_{i=1}^d$ forms a POVM for each $J$. 
From the definition \eqref{GSIC_MUM} and the fact that $(L_i^{(J)})_{i=1}^d$ forms a partition of $M(d^2)$, we observe 
\begin{equation}
\sum_{i=1}^{d}M_i^{(J)}=\sum_{i=1}^{d}\sum_{k\in L_i^{(J)}}G_k=\sum_{k=1}^{d^2}G_k=\I. 
\end{equation}
Since each $G_k \geq 0$, it follows that $M_i^{(J)}\geq0$. 

Next, we confirm that $(M_i^{(J)})_{i=1}^d$ satisfies the trace conditions required for MUMs. 
We observe 
\begin{equation}
\tr M_i^{(J)} = \sum_{k\in L_i^{(J)}}\tr G_k  =  \sum_{k\in L_i^{(J)}}\frac{1}{d} = 1 
\end{equation}
and 
\begin{eqnarray}
\tr M_i^{(J)}M_{i'}^{(J')}
&=& \sum_{k\in L_i^{(J)}}\sum_{l\in L_{i'}^{(J')}}\tr G_kG_l\\
&=&\sum_{k\in L_i^{(J)}}\sum_{l\in L_{i'}^{(J')}}\{\delta_{kl}(a-b)+b\} \\
&=&\delta_{JJ'}\delta_{ii'}\{d(a-b)+bd^2\} + \delta_{JJ'} (1-\delta_{ii'})bd^2 \nonumber\\
&& + (1-\delta_{JJ'})(a-b+bd^2) \\
&=&\delta_{JJ'}\delta_{ii'}\frac{ad^2+1}{d+1} + \delta_{JJ'} (1-\delta_{ii'})\frac{d(1-ad)}{d^2-1} + (1-\delta_{JJ'})\frac{1}{d}. 
\end{eqnarray}

Finally, we evaluate the range of the efficiency parameter $\kappa$. 
Given $\kappa = \tr {M_i^{(J)}}^2 = \frac{ad^2+1}{d+1}$ and the condition $\frac{1}{d^3} < a \leq \frac{1}{d^2}$, 
we find that $\kappa$ satisfies $\frac{1}{d}<\kappa \leq\frac{2}{d+1}$. 
Therefore $(M_i^{(J)})_{i=1}^{d^2}$ ($J=1,2,\ldots , d+1$) form MUMs with the efficiency parameter in this range. 
\end{proof}

\begin{theorem}\label{Thm_GSIC_MUM_app} 
Let $(G_k)_{k=1}^{d^2}$ be a GSIC POVM with the efficiency parameter $a$, 
and let $(L_i^{(J)})_{i=1}^d$ ($J=1,2,\ldots ,d+1$) be a complete set of MUSs. 
Define 
\begin{equation}
M_i^{(J)} = (d+1)\sum_{k\in L_i^{(J)}}G_k -\I \quad  (i=1,2,\dots,d,\ J=1,2,\dots,d+1). \label{GSIC_MUM_app}
\end{equation}
Then, 
\begin{enumerate}
\item[(i)] 
$(M_i^{(J)})_{i=1}^d$ ($J=1,2,\ldots , d+1$) form an MU system with the free parameter 
$\kappa' = d^2(d+1)a - 1$ in the range $\frac{1}{d} < \kappa' \leq 1$ if $a \leq \frac{2}{d^2(d+1)}$, 
\item[(ii)] 
$(M_i^{(J)})_{i=1}^d$ ($J=1,2,\ldots , d+1$) form MUMs with the efficiency parameter 
$\kappa = d^2(d+1)a-1$ in the range $\frac{1}{d} <\kappa \leq \frac{1}{d-1}$ if $a \leq \frac{1}{d(d^2-1)}$. 
\end{enumerate}
\end{theorem}

\begin{proof}
(i) 
To prove this part, we first verify that $\sum_{i=1}^dM_i^{(J)} = \I$ for each $J$. 
Using the definition \eqref{GSIC_MUM_app} and the fact that $(L_i^{(J)}){i=1}^d$ forms a partition of $M(d^2)$, 
we have 
\begin{equation}
\sum_{i=1}^dM_i^{(J)} = (d+1)\sum_{i=1}^d\sum_{k\in L_i^{(J)}}G_k -\sum_{i=1}^d\I = (d+1)\sum_{k=1}^{d^2}G_k -d\I =\I. 
\end{equation}

Next, we confirm that $(M_i^{(J)})_{i=1}^d$ satisfies the trace conditions required for MU systems. 
We observe 
\begin{equation}
\tr M_i^{(J)} = (d+1)\sum_{k\in L_i^{(J)}}\frac{1}{d}-d =1
\end{equation}
and 
\begin{eqnarray}
\tr M_i^{(J)}M_{i'}^{(J')} 
&=& \tr\Bigg\{(d+1)^2\sum_{k\in L_{i}^{(J)}}\sum_{k'\in L_{i'}^{(J')}}G_kG_{k'} \nonumber\\ 
&& -(d+1)\Bigg(\sum_{k\in L_{i}^{(J)}}G_k + \sum_{k'\in L_{i'}^{(J')}}G_{k'}\Bigg)+\I\Bigg\}\\
&=& (d+1)^2\left\{\sum_{k\in L_{i}^{(J)}}\sum_{k'\in L_{i'}^{(J')}}(a-b)\delta_{kk'} +\sum_{k\in L_{i}^{(J)}}\sum_{k'\in L_{i'}^{(J')}}b\right\} \nonumber\\
&& -2(d+1)\sum_{k\in L_{i}^{(J)}}\frac{1}{d}+d\\
&=& (d+1)^2\Bigg\{(a-b)\sum_{k\in L_{i}^{(J)}}\sum_{k'\in L_{i'}^{(J')}}\delta_{kk'}+d^2b\Bigg\} -d-2 \\
&=& \delta_{JJ'}\delta_{ii'}\{d^2(d+1)a-1\}  + \delta_{JJ'}(1-\delta_{ii'})\left\{d(d+1)\frac{1-ad}{d-1}-d-2\right\}\nonumber\\
&& +(1-\delta_{JJ'})\frac{1}{d}. 
\end{eqnarray} 

Finally, we evaluate the range of the free parameter $\kappa'$. 
Given $\kappa' = \tr {M_i^{(J)}}^2 = d^2(d+1)a-1$ and the condition $a \leq \frac{2}{d^2(d+1)}$, 
we find that $\kappa'$ satisfies $\frac{1}{d} < \kappa' \leq 1$. 
Therefore $(M_i^{(J)})_{i=1}^{d^2}$ ($J=1,2,\ldots , d+1$) form an MU system with the free parameter in this range if $a \leq \frac{2}{d^2(d+1)}$. 

(ii) 
Since (i) has verified $\sum_{i=1}^dM_i^{(J)} = \I$ and the trace conditions required for MUMs, 
it remains to check the positivity of $M_i^{(J)}$ and the range of the efficiency parameter. 
We first consider the positivity of $M_i^{(J)}$. 
Let $x_1\geq x_2\geq\cdots \geq x_d =: \eta_{\min}$ denote the eigenvalues of $M_i^{(J)}$ in the descending order. 
Then, we have $\sum_{j=1}^dx_j=\tr M_i^{(J)} =1$ and $\sum_{j=1}^{d}x_j^2 = \tr {M_i^{(J)}}^2 = d^2(d+1)a-1$. 
Define $y_j :=c_{d,a}(x_j-\frac{1}{d})$, where $c_{d,a}:=\sqrt{\frac{2d}{(d+1)(ad^3-1)}}$. 
Then, $y_1\geq y_2\geq\cdots \geq y_d =: \tilde\eta_{\min}, \sum_{j=1}^dy_j=0$, and $\sum_{j=1}^dy_j^2=2$ hold. 
According to Proposition 1-[I] in the paper \cite{Kimura2005}, the following inequality holds: 
\begin{equation}
\sqrt{\frac{2}{d(d-1)}}\leq |\tilde\eta_{\min}|\leq\sqrt{\frac{2(d-1)}{d}}. 
\end{equation}
If $\eta_{\min}>\frac{1}{d}$, $\sum_{j=1}^dx_j>1$, contradicting $\sum_{j=1}^dx_j=1$. 
Therefore, $\eta_{\min}\leq\frac{1}{d}$. 
From $\tilde\eta_{\min}=c_{d,a}(\eta_{\min}-\frac{1}{d})\leq 0$, 
we obtain the bound 
\begin{equation}
-\sqrt{\frac{2(d-1)}{d}}\leq \tilde\eta_{\min}\leq -\sqrt{\frac{2}{d(d-1)}}. 
\end{equation}
This yields the following lower bound for $\eta_{\min}$: 
\begin{equation}
\eta_{\min} \geq \frac{1}{d}\{ 1-\sqrt{(d+1)(d-1)(ad^3-1)}\}. 
\end{equation}
If $a\leq \frac{1}{d(d^2-1)}$, then we observe $\eta_{\min}\geq 0$ which implies $M_i^{(J)}\geq 0$. 

Finally, we evaluate the range of the efficiency parameter $\kappa$. 
Given $\kappa = \tr {M_i^{(J)}}^2 = d^2(d+1)a-1$ and the condition $a \leq \frac{1}{d(d^2-1)}$, 
we find that $\kappa$ satisfies $\frac{1}{d} <\kappa \leq \frac{1}{d-1}$. 
Therefore $(M_i^{(J)})_{i=1}^{d^2}$ ($J=1,2,\ldots , d+1$) form MUMs with the free parameter in this range if $a \leq \frac{1}{d(d^2-1)}$. 
\end{proof}

Having discussed constructions of MUMs from GSIC POVMs, we now turn to the reverse direction. 
In the following, we present two constructions of GSIC POVMs by means of MUMs. 
See Appendix \ref{App_ex_GSIC} for examples of the constructed GSIC POVMs in the following theorems. 

\begin{theorem} \label{Thm_MUM_GSIC} 
Let $(M_i^{(J)})_{i=1}^d$ ($J=1,2,\ldots , d+1$) be MUMs with the efficiency parameter $\kappa$, 
and let $s$ be the decision function. 
Define 
\begin{equation}
G_k=\frac{1}{d(d+1)}\sum_{J=1}^{d+1}M_{s(k,J)}^{(J)} \quad (k=1,2,\dots,d^2). \label{MUM_GSIC}
\end{equation}
Then, $(G_k)_{k=1}^{d^2}$ forms a GSIC POVM with the efficiency parameter $\frac{1}{d^3}<a=\frac{\kappa+1}{d^2(d+1)}\leq \frac{2}{d^2(d+1)}$. 
\end{theorem} 

\begin{proof} 
To prove the theorem, we first verify that $(G_k)_{k=1}^{d^2}$ forms a POVM. 
From the definition \eqref{MUM_GSIC}, we observe 
\begin{equation}
\sum_{k=1}^{d^2}G_k 
= \frac{1}{d(d+1)}\sum_{J=1}^{d+1}\sum_{k=1}^{d^2}M_{s(k,J)}^{(J)} 
= \frac{1}{d(d+1)}\sum_{J=1}^{d+1}d\I
= \I. 
\end{equation} 
Since $M_i^{(J)}\geq0$, it follows that $G_k\geq0$. 

Next, we confirm that $(G_k)_{k=1}^{d^2}$ satisfies the trace condition required for GSIC POVMs. 
We observe 
\begin{eqnarray}
\tr G_kG_l &=& \frac{1}{d^2(d+1)^2}\sum_{J,J'=1}^{d+1} \tr M_{s(k,J)}^{(J)}M_{s(l,J')}^{(J')} \\
&=& \frac{\kappa+1}{d^2(d+1)}\delta_{kl} +\frac{d^2+d-\kappa-1}{d^2(d+1)^2(d-1)}(1-\delta_{kl}). 
\end{eqnarray} 

Finally, we evaluate the range of the efficiency parameter $a$. 
Given $a = \tr G_k^2 = \frac{\kappa+1}{d^2(d+1)}$ and the condition $\frac{1}{d} < \kappa \leq 1$, we find that $a$ satisfies $\frac{1}{d^3} < a \leq \frac{2}{d^2(d+1)}$. 
Therefore, $(G_k)_{k=1}^{d^2}$ forms a GSIC POVM with the efficiency parameter in this range. 
\end{proof}

\begin{theorem}\label{Thm_MUM_GSIC_app} 
Let $(M_i^{(J)})_{i=1}^d$ ($J=1,2,\ldots , d+1$) be MUMs with the efficiency parameter $\kappa$, 
and let $s$ be the decision function. 
Define 
\begin{equation}
G_k = \frac{1}{d}\left(\sum_{J=1}^{d+1}M_{s(k,J)}^{(J)}-\I\right) \quad (k=1,2,\ldots ,d^2). \label{MUM_GSIC_app}
\end{equation}
Then, 
\begin{enumerate}
\item[(i)] 
$(G_k)_{k=1}^{d^2}$ forms a GSIC system with the free parameter $a' = \frac{1}{d^2}\{ (d+1)\kappa -1\}$ in the range $\frac{1}{d^2} < a' \leq \frac{1}{d^2}$ if $\kappa \leq \frac{2}{d+1}$, 
\item[(ii)] 
$(G_k)_{k=1}^{d^2}$ forms a GSIC POVM with the efficiency parameter $a = \frac{1}{d^2}\{ (d+1)\kappa -1\}$ in the range $\frac{1}{d^2} < a \leq \frac{1}{d^2(d-1)}$ if $\kappa \leq \frac{d}{d^2-1}$, 
\item[(iii)] 
$(G_k)_{k=1}^{d^2}$ forms a COB if $\kappa =1$ (i.e., $(M_i^{(J)})_{i=1}^d$ forms MUBs). 
In this case, Theorem~\ref{Thm_YK22} yields a GSIC POVM from the resulting COB. 
\end{enumerate}
\end{theorem}

\begin{proof}
(i) 
To prove this part of the theorem, we first verify that $\sum_{k=1}^{d^2}G_k = \I$. 
Using the definition \eqref{MUM_GSIC_app}, we have 
\begin{equation}
\sum_{k=1}^{d^2}G_k = \frac{1}{d}\left(\sum_{J=1}^{d+1}\sum_{k=1}^{d^2}M_{s(k,J)}^{(J)}-\sum_{k=1}^{d^2}\I\right) 
= \frac{1}{d}\left( \sum_{J=1}^{d+1}d\I- d^2\I\right) 
=\I. 
\end{equation}

Next, we confirm that $(G_k)_{k=1}^{d^2}$ satisfies the trace condition required for GISC systems. 
From $\sum_{J,J'=1}^{d+1}\tr  M_{s(k,J)}^{(J)} M_{s(k,J')}^{(J')} = (d+1)(\kappa +1)$ and 
$\sum_{J,J'=1}^{d+1}\tr M_{s(k,J)}^{(J)} M_{s(l,J')}^{(J')}=\frac{1}{d-1}(d^2+d-1-\kappa)$, 
we observe 
\begin{eqnarray}
\tr G_kG_l &=& \frac{1}{d^2}\tr \left(\sum_{J,J'=1}^{d+1} M_{s(k,J)}^{(J)} M_{s(l,J')}^{(J')} -2\sum_{J=1}^{d+1}M_{s(k,J)}^{(J)}+\I\right)\\
&=& \frac{1}{d^2}\left(\tr \sum_{J,J'=1}^{d+1} M_{s(k,J)}^{(J)} M_{s(l,J')}^{(J')} - d-2\right)\\
&=& \frac{1}{d^2}\{ (d+1)\kappa -1\}\delta_{kl} +\frac{1}{d^2(d-1)}(1-\kappa)(1-\delta_{kl}). 
\end{eqnarray}

Finally, we evaluate the range of the free parameter $a'$. 
Given $a' = \tr G_k^2 = \frac{1}{d^2}\{ (d+1)\kappa -1\}$ and the condition $\kappa \leq \frac{2}{d+1}$, 
we find that $a'$ satisfies $\frac{1}{d^2} < a' \leq \frac{1}{d^2}$. 
Therefore, $(G_k)_{k=1}^{d^2}$ forms a GSIC system with the free parameter in this range if $\kappa \leq \frac{2}{d+1}$. 

(ii) 
Since (i) has verified $\sum_{k=1}^{d^2}G_k=\I$ and the trace condition required for GSIC POVMs, 
it remains to check the positivity of $G_k$ and the range of the efficiency parameter. 
We first consider the positivity of $G_k$. 
Let $x_1\geq x_2\geq \cdots \geq x_d=:\lambda_{\min}$ denote the eigenvalues of $G_k$ in the descending order. 
Then, we have $\sum_{j=1}^dx_j = \tr G_k = \frac{1}{d}$ and $\sum_{j=1}^dx_j^2 = \tr G_k^2 = \frac{1}{d^2}\{ (d+1)\kappa -1\}$. 
Define $y_j:=c_{d,\kappa}(x_j-\frac{1}{d^2})$, where $c_{d,\kappa}:=d\sqrt{\frac{2d}{d(d+1)\kappa -d-1}}$. 
Then, $y_1\geq y_2\geq \cdots \geq y_d=:\tilde\lambda_{\min}, \sum_{j=1}^dy_j=0$, and $\sum_{j=1}^{d}y_j^2=2$ hold. 
According to Proposition 1-[I] in the paper \cite{Kimura2005}, the following inequality holds: 
\begin{equation}
\sqrt{\frac{2}{d(d-1)}}\leq |\tilde\lambda_{\min}|\leq\sqrt{\frac{2(d-1)}{d}}. 
\end{equation}
If $\lambda_{\min}>\frac{1}{d^2}$, $\sum_{j=1}^dx_j>\frac{1}{d}$, contradicting $\sum_{j=1}^dx_j = \frac{1}{d}$. 
Therefore, $\lambda_{\min}\leq\frac{1}{d^2}$. 
From $\tilde\lambda_{\min}=c_{d,\kappa}(\lambda_{\min}-\frac{1}{d^2}) \leq 0$, 
we obtain the bound 
\begin{equation}
-\sqrt{\frac{2(d-1)}{d}}\leq \tilde\lambda_{\min}\leq -\sqrt{\frac{2}{d(d-1)}}. 
\end{equation}
This yields the following lower bound for $\lambda_{\min}$: 
\begin{equation}
\lambda_{\min} \geq \frac{1}{d^2}-\frac{1}{c_{d,\kappa}}\sqrt{\frac{2(d-1)}{d}}. 
\end{equation}
If $\kappa\leq \frac{d}{(d^2-1)}$, then we observe $\lambda_{\min}\geq 0$ which implies $G_k\geq 0$. 

Finally, we evaluate the range of the efficiency parameter $a$. 
Given $a = \tr G_k^2 = \frac{1}{d^2}\{ (d+1)\kappa -1\}$ and the condition $\kappa \leq \frac{d}{(d^2-1)}$, 
we find that $a$ satisfies $\frac{1}{d^2} < a \leq \frac{1}{d^2(d-1)}$. 
Therefore, $(G_k)_{k=1}^{d^2}$ forms a GSIC POVM with the efficiency parameter in this range if $\kappa \leq \frac{d}{(d^2-1)}$. 

(iii) 
To prove this part, we verify that 
each $G_k$ is an Hermitian operator, 
$\sum_{k=1}^{d^2}G_k=\I$, 
and $\tr G_kG_l=\frac{\delta_{kl}}{d}$. 
The Hermiticity of $G_k$ follows directly from the definition \eqref {MUM_GSIC_app}. 
$\sum_{k=1}^{d^2}G_k=\I$ was shown in part (i). 
If $\kappa = 1$, the trace condition yields $\tr G_kG_l=\frac{\delta_{kl}}{d}$, implying that $(G_k)_{k=1}^{d^2}$ forms a COB if $\kappa = 1$. 
\end{proof}


\section{Discussion}\label{disc}
To initiate the discussion, we summarize the structural correspondences among the proposed constructions. 
By solving (\ref{GSIC_MUM}) in Theorem \ref{Thm_GSIC_MUM} for $G_k$, we obtain (\ref{MUM_GSIC_app}) in Theorem \ref{Thm_MUM_GSIC_app}. 
By solving (\ref{MUM_GSIC}) in Theorem \ref{Thm_MUM_GSIC} for $M_i^{(J)}$, we obtain (\ref{GSIC_MUM_app}) in Theorem \ref{Thm_GSIC_MUM_app}. 

In the case of $d=2$, (\ref{GSIC_MUM_app}) and (\ref{MUM_GSIC_app}) yield MUBs and a SIC POVM, respectively, when a GSIC POVM with $a=\frac{1}{6}$ and MUMs with $\kappa = \frac{2}{3}$ are used. 
These observations indicate that MUBs can be constructed without a SIC POVM, and similarly, a SIC POVM can be obtained without MUBs.
However, in general dimensions $d\neq 2$, the efficiency parameters of both MUMs and GSIC POVMs derived in Theorem \ref{Thm_GSIC_MUM} through \ref{Thm_MUM_GSIC_app} cannot reach their respective maximum values of $1$ and $\frac{1}{d^2}$. 
Thus, MUBs and SIC POVMs cannot be constructed by these constructions in general dimensions $d\neq 2$. 

The efficiency parameter $\kappa$ of MUMs, as presented in Theorem \ref{Thm_GSIC_MUM} and \ref{Thm_GSIC_MUM_app}, is a monotonically increasing function of the efficiency parameter $a$ of the  GSIC POVM used in the construction. 
However, Theorem \ref{Thm_GSIC_MUM_app} imposes the constraint $a \leq \frac{1}{d(d^2-1)}$, which excludes the SIC POVM case $a = \frac{1}{d^2}$. 
Thus, not only is a SIC POVM unnecessary for constructing MUMs in this framework, but it is also explicitly excluded. 
Similarly, the efficiency parameter $a$ of GSIC POVMs, as presented in Theorem \ref{Thm_MUM_GSIC} and \ref{Thm_MUM_GSIC_app}, 
is a monotonically increasing function of the efficiency parameter $\kappa$ of MUMs used in the construction. 
However, Theorem \ref{Thm_MUM_GSIC_app} imposes the constraint $\kappa \leq \frac{d}{d^2 - 1}$, which excludes the MUB case $\kappa = 1$. 
Thus, MUBs are not only unnecessary for constructing GSIC POVMs in this framework, but also explicitly excluded. 

Finally, we propose another direction for this study. 
$(N,M)$-POVMs \cite{Siudziska2022} consist of $N$ sets of POVMs, each containing $M$ POVM elements, and generalize GSIC POVMs and MUMs. 
There are various choices of $(N, M)$ under the condition $(M-1)N=d^2-1$, such as $(1,d^2)$ (GSIC POVM), $(d+1, d)$ (MUMs), $(d^2-1,2)$, and $(d-1,d+2)$. 
As with GSIC POVMs and MUMs, a construction method for $(N,M)$-POVMs using a traceless Hermitian orthonormal basis has been proposed. 
Furthermore, $(N,M)$-POVMs have been extended to a broader framework known as generalized symmetric measurements \cite{Siudziska2024}, 
for which construction methods based on a traceless Hermitian orthonormal basis have also been proposed. 
From Proposition \ref{COB_ONB}, we can obtain traceless Hermitian orthonormal bases by using COBs. 
Therefore, $(N,M)$-POVMs and generalized symmetric measurements can be constructed using COBs. 
Furthermore, from part (iii) of Theorem \ref{Thm_MUM_GSIC_app}, COBs can be constructed from MUBs. 
These observations suggest the possibility of a structural relationship among $(N,M)$-POVMs, generalized symmetric measurements, GSIC POVMs, and MUMs. 
To establish such connections, different types of Latin squares, distinct from MUSs, may be necessary to relate $(N,M)$-POVMs and generalized symmetric measurements to GSIC POVMs or MUMs. 
A detailed investigation of this direction will be presented elsewhere.


\section{Summary}\label{sum} 
GSIC POVMs and MUMs are well-suited for linear quantum state tomography, and share several structural similarities. 
In this study, we investigated the connection between GSIC POVMs and MUMs. 
By focusing on the previous constructions of GSIC POVMs and MUMs, we explored the construction of GSIC POVMs by means of MUMs, and vice versa. 
We can observe a comprehensive connection between GSIC POVMs and MUMs through the previous constructions, however, this connection involves intricate expressions. 
To address this, we presented a simpler and more direct connection between them through the complete set of MUSs. 
In particular, we presented the constructions of MUMs by means of GSIC POVMs (Theorem \ref{Thm_GSIC_MUM} and \ref{Thm_GSIC_MUM_app}). 
We also presented the constructions of GSIC POVMs by means of MUMs (Theorem \ref{Thm_MUM_GSIC} and \ref{Thm_MUM_GSIC_app}). 
The constructions in Theorems \ref{Thm_MUM_GSIC_app} and \ref{Thm_GSIC_MUM_app} can be derived from those in Theorems \ref{Thm_GSIC_MUM} and \ref{Thm_MUM_GSIC}, respectively.
In the present constructions, the efficiency parameter of MUMs is a monotonically increasing function of the efficiency parameter of GSIC POVMs, and vice versa. 
Notably, in the two-dimensional case, a SIC POVM and MUBs can be obtained without directly using MUBs and SIC POVMs, respectively. 
Furthermore, Theorems \ref{Thm_GSIC_MUM_app} and \ref{Thm_MUM_GSIC_app} show that SIC POVMs and MUBs are not only unnecessary but also prohibited from being used in the corresponding constructions.


\begin{appendices}

\section{Examples of MUSs}\label{App_ex}
In the case of $d=2$, a complete set of MUSs is given by: 
\begin{eqnarray}
L_1^{(1)}=\{ 1,2\}, \quad L_2^{(1)}=\{ 3,4\}, \nonumber\\
L_1^{(2)}=\{ 1,3\}, \quad L_2^{(2)}=\{ 2,4\}, \nonumber\\
L_1^{(3)}=\{ 1,4\}, \quad L_2^{(3)}=\{ 2,3\}. \label{MUSd2}
\end{eqnarray}
In the case of $d=3$, a complete set of MUSs is given by: 
\begin{eqnarray}
L_1^{(1)}=\{ 1,2,3\}, \quad L_2^{(1)}=\{ 4,5,6\}, \quad L_3^{(1)}=\{ 7,8,9\}, \nonumber\\
L_1^{(2)}=\{ 1,4,7\}, \quad L_2^{(2)}=\{ 2,5,8\}, \quad L_3^{(2)}=\{ 3,6,9\}, \nonumber\\
L_1^{(3)}=\{ 1,5,9\}, \quad L_2^{(3)}=\{ 2,6,7\}, \quad L_3^{(3)}=\{ 3,4,8\}, \nonumber\\
L_1^{(4)}=\{ 1,6,8\}, \quad L_2^{(4)}=\{ 2,4,9\}, \quad L_3^{(4)}=\{ 3,5,7\}. 
\end{eqnarray}

\section{Examples of MUMs}\label{App_ex_MUM}
For the complete set of MUSs \eqref{MUSd2} and a GSIC POVM $(G_k)_{k=1}^{4}$ in the case of $d=2$, 
the following MUMs are obtained through the construction in Theorem \ref{Thm_GSIC_MUM}: 
\begin{eqnarray}
M_1^{(1)} = G_1+G_2, \quad M_2^{(1)}=G_3+G_4, \nonumber\\
M_1^{(2)} = G_1+G_3, \quad M_2^{(2)}=G_2+G_4, \nonumber\\
M_1^{(3)} = G_1+G_4, \quad M_2^{(3)}=G_2+G_3. 
\end{eqnarray}
The following MUMs are obtained through the construction in Theorem \ref{Thm_GSIC_MUM_app}: 
\begin{eqnarray}
M_1^{(1)} = 3(G_1+G_2)-\I, \quad  M_2^{(1)}=3(G_3+G_4)-\I, \nonumber\\
M_1^{(2)} = 3(G_1+G_3)-\I, \quad  M_2^{(2)}=3(G_2+G_4)-\I, \nonumber\\
M_1^{(3)} = 3(G_1+G_4)-\I, \quad  M_2^{(3)}=3(G_2+G_3)-\I. \label{exMUMd2}
\end{eqnarray}
If a GSIC POVM with $a=\frac{1}{6}$ is used, which is not a SIC POVM, the resulting MUMs in \eqref{exMUMd2} form MUBs in the case of $d=2$. 

\section{Examples of GSIC POVMs}\label{App_ex_GSIC}
For the complete set of MUSs \eqref{MUSd2} and MUMs $(M_i^{(J)})_{i=1}^{2}$ ($J=1,2,3$) in the case of $d=2$, 
the following GSIC POVM is obtained through the construction in Theorem \ref{Thm_MUM_GSIC}: 
\begin{eqnarray}
G_1 = \frac{1}{6}(M_1^{(1)}+M_1^{(2)}+M_1^{(3)}), \quad  
G_2 = \frac{1}{6}(M_1^{(1)}+M_2^{(2)}+M_2^{(3)}), \nonumber\\
G_3 = \frac{1}{6}(M_2^{(1)}+M_1^{(2)}+M_2^{(3)}), \quad  
G_4 = \frac{1}{6}(M_2^{(1)}+M_2^{(2)}+M_1^{(3)}). 
\end{eqnarray}
The following GSIC POVM is obtained through the construction in Theorem \ref{Thm_MUM_GSIC_app}: 
\begin{eqnarray}
G_1 = \frac{1}{2}(M_1^{(1)}+M_1^{(2)}+M_1^{(3)}-\I), \quad  
G_2 = \frac{1}{2}(M_1^{(1)}+M_2^{(2)}+M_2^{(3)}-\I), \nonumber\\
G_3 = \frac{1}{2}(M_2^{(1)}+M_1^{(2)}+M_2^{(3)}-\I), \quad  
G_4 = \frac{1}{2}(M_2^{(1)}+M_2^{(2)}+M_1^{(3)}-\I). \label{exGSICd2}
\end{eqnarray}
If MUMs with $\kappa = \frac{2}{3}$ are used, which are not MUBs, the resulting GSIC POVM in \eqref{exGSICd2} forms a SIC POVM in the case of $d=2$. 




\end{appendices}

\end{document}